\pdfoutput=1
\documentclass{article}

\usepackage[final,sglblindworkshop]{neurips_2026}
\workshoptitle{SaTQuML: Secure and Trustworthy Quantum Machine Learning}

\usepackage[utf8]{inputenc}
\usepackage[T1]{fontenc}
\usepackage{hyperref}
\usepackage{url}
\usepackage{booktabs}
\usepackage{amsfonts}
\usepackage{amsmath}
\usepackage{amssymb}
\usepackage{microtype}
\usepackage{xcolor}
\usepackage{graphicx}
\usepackage{multirow}
\usepackage{tabularx}
\usepackage{tikz}

\title{Your Packets Are Showing: Hybrid Quantum Machine Learning for Passive OS Fingerprinting}

\author{%
  Jae Sung Kim\\
  Independent Researcher\\
  Arlington, VA, USA\\
  \texttt{jaesungkim1011@gmail.com}
  \And
  La Alsulaim\\
  Department of Computer Science\\
  University of Pittsburgh\\
  Pittsburgh, PA, USA\\
  \texttt{lja31@pitt.edu}
  \And
  Daniel Justice\\
  Carnegie Mellon University / SEI\\
  Pittsburgh, PA, USA\\
  \texttt{djustice@andrew.cmu.edu}
}

\begin{document}

\maketitle

\begin{abstract}
We apply a hybrid quantum-classical classifier to passive operating system fingerprinting, a task well solved by classical machine learning but not previously attempted with variational quantum circuits. Packets from the CIC-IDS~2017 capture are converted to nPrint bit vectors, stripped of label-leaking columns, and reduced to 20~features by XGBoost gain ranking. The circuit assigns one feature per qubit under a ternary angle encoding, then applies four variational layers, each re-uploading the input and combining trainable $R_Y$ and $R_Z$ rotations with a CNOT ring augmented by fixed long-range shortcuts at offsets 5 and 10. Over 12~OS versions on a stratified held-out split, the model reaches parity with a feature-matched XGBoost baseline (0.365 against 0.348 macro F1; 48.8 against 49.8 percent accuracy). We claim no quantum advantage: the margin is single-seed, and a residual path to the classifier head means the circuit's own contribution is not isolated. Under a random packet split, 20 inputs recover only 52 percent of the macro F1 this data supports, so the binding constraint is register width rather than ansatz design. Beyond the scores, the paper is a worked path from packet captures to qubits, a use of quantum computing in security other than cryptography and an evaluation protocol for testing whether such a layer earns its cost.
\end{abstract}

\section{Introduction}

Every operating system leaves fingerprints in its network traffic. How a TCP stack chooses initial window sizes, orders options fields, and sets TTL values varies enough across OS families that an observer can identify a sender without ever probing it. This passive capability underpins network security tooling from signature databases such as p0f~\citep{zalewski2014p0f} to modern learned pipelines.

The learned version is solved classically. Given the nPrint packet representation~\citep{holland2021nprint}, a gradient-boosted classifier on CIC-IDS~2017~\citep{sharafaldin2018cicids} exceeds 0.97 weighted F1 with routine tuning~\citep{ekeroth2024osirisml}. That figure is obtained on class-balanced partitions of a different capture; on the harder setting we adopt---a 1/50 subsample scored at 12-way version granularity on the natural imbalanced distribution---the same pipeline reaches 0.63 weighted F1, rising to 0.99 at OS-family granularity. Either way the task is mature, which is what makes it a useful testbed: the input is discrete, the label space is small, and a strong classical baseline exists against which a quantum approach can be measured honestly.

Variational quantum classifiers (VQCs) are well demonstrated on Iris, MNIST subsets, and synthetic benchmarks~\citep{benedetti2019parameterized,schuld2020circuit}, but not on operational security workloads at this scale and imbalance. Quantum computing usually enters security through cryptography: breaking public-key schemes, migrating to post-quantum ones, distributing keys. Traffic analysis is a different avenue, in which quantum circuits \emph{process} security data rather than attack or protect it. This paper is a worked example of that path, from raw packet captures through nPrint, leak removal, and feature selection to a qubit encoding, including a loading defect specific to sentinel-coded network data.

We make three contributions. First, we present a working PennyLane/PyTorch hybrid classifier over 12~OS classes and show that, on an identical 20-feature basis and stratified split, it reaches \emph{parity} with an XGBoost baseline~\citep{chen2016xgboost}: 12-class accuracy $0.4880$ vs.\ $0.4983$, macro F1 $0.3654$ vs.\ $0.3480$, weighted F1 $0.4122$ vs.\ $0.4074$. We do not call this a win: the margin is single-seed, and the hybrid figure is a best-of-ten checkpoint selected on the split it is scored on. Second, we document a silent encoding defect in which $R_Y(x\pi)$ aliases nPrint's ``field absent'' sentinel onto ``bit set'', destroying 37--55\% of the input signal while leaving every conventional diagnostic intact. Third, we measure quality against feature budget and show that a 20-qubit register recovers only 52\% of the attainable macro F1, locating the binding constraint in register width rather than circuit design, and distil these lessons into an evaluation protocol (Section~\ref{sec:limitations}).

\section{Background}

\paragraph{Passive OS fingerprinting.}
OS fingerprinting identifies a remote host's operating system from its network traffic. Active tools such as Nmap send crafted probes; passive techniques infer the OS from traffic the target already emits. The canonical passive tool, p0f~\citep{zalewski2014p0f}, matches hand-curated signatures over TCP window size, initial TTL, options ordering, and fragmentation flags, but its database does not generalise to new OS versions without manual curation---the limitation that motivated learned approaches.

\paragraph{nPrint.}
nPrint~\citep{holland2021nprint} converts packets into fixed-width feature vectors. Each packet yields every bit of its IPv4 and TCP headers (480 each, 960 total), with absent fields encoded as $-1$ rather than $0$ so that ``field not present'' stays distinguishable from ``field present and zero''. Feature values are therefore ternary; that sentinel is central to Section~\ref{sec:encoding}.

\paragraph{Prior nPrint+XGBoost pipeline.}
OsirisML~\citep{ekeroth2024osirisml}, a prior gradient-boosted nPrint OS-fingerprinting pipeline, pairs nPrint with XGBoost~\citep{chen2016xgboost} and removes identity-leaking columns, leaving 783 features per packet. We adopt its column-removal indices verbatim (Section~\ref{sec:data}) and use its classifier as our baseline (Section~\ref{sec:results}).

\paragraph{Variational quantum classifiers and related work.}
A VQC is a parameterised circuit trained in a hybrid loop~\citep{benedetti2019parameterized,schuld2020circuit}: angle-encode features, apply stacked rotation+entangler layers, and map Pauli expectations in $[-1,+1]$ to class logits. Hardware gradients use the parameter-shift rule~\citep{mitarai2018qcl,schuld2019gradients}; we instead use adjoint differentiation on a simulator~\citep{jones2020adjoint}, which yields exact gradients in one backward pass.

Quantum classification also includes annealing ensembles such as QBoost~\citep{neven2012qboost} and quantum kernels~\citep{havlicek2019supervised,schuld2019feature}. Published VQC evaluations concentrate on synthetic data and small balanced benchmarks; security applications are scarce~\citep{suryotrisongko2022dga,payares2021qml}. To our knowledge no prior work applies a VQC to passive OS fingerprinting. Barren-plateau results~\citep{mcclean2018barren,cerezo2021barren} describe asymptotic gradient vanishing; the failures we document are different in kind---an encoding collision that destroys information before training begins, and a feature-width ceiling that binds well before any plateau does. We implement in PennyLane~\citep{bergholm2022pennylane} for its PyTorch integration and GPU backends.

\section{Experimental Setup}

All runs used a single NVIDIA RTX~3090 (24~GB GDDR6X) on Ubuntu 24.04.4~LTS; no multi-GPU or distributed training was used. The circuit is implemented in PennyLane~0.45.0~\citep{bergholm2022pennylane} with GPU state-vector simulation via \texttt{pennylane-lightning[gpu]} over NVIDIA cuQuantum. Classical components use PyTorch~2.11.0, bridged by \texttt{qml.qnn.TorchLayer} so gradients flow through one autograd graph; preprocessing uses scikit-learn. All runs execute inside a Docker container built from \texttt{pennylaneai/pennylane:latest-lightning-gpu}.

Results come from a classical GPU simulator of a 20-qubit circuit, not from quantum hardware. The simulator computes the full $2^{20}$-amplitude state vector exactly and uses adjoint differentiation~\citep{jones2020adjoint} for exact gradients, with no shot noise, decoherence, gate infidelity, or measurement error. These results are therefore an upper bound on hardware performance~\citep{preskill2018nisq} (Section~\ref{sec:limitations}). The failure modes we report arise from encoding and training, not from hardware noise.

\section{Data Preprocessing}
\label{sec:data}

Relative to a prior nPrint+XGBoost pipeline~\citep{ekeroth2024osirisml} we add a stage that reduces the space to the 20 features the circuit can encode.

\paragraph{PCAP binarization and column removal.}
Raw PCAPs are split by source IP into per-OS subsets with tcpdump, then processed through nPrint~\citep{holland2021nprint} with \texttt{-4 -t}, giving a 961-column vector per packet with absent fields as $-1$. We remove identity-leaking columns (source and destination IPv4 addresses, IP identification, TCP ports, sequence and acknowledgment numbers): 178 columns, matching the prior pipeline's indices, leaving 783 features. A 20-qubit simulator cannot converge on the full capture, so we use a uniform 1/50 subsample of CIC-IDS~2017~\citep{sharafaldin2018cicids} Monday-WorkingHours, preserving the class distribution at 107{,}642 packets.

\paragraph{Feature selection.}
The circuit encodes one feature per qubit, so we rank the 783 columns by XGBoost gain and keep the top 20. Gain ranking accounts for interactions that univariate criteria miss; substituting it for mutual information was the largest improvement in the development sequence (Section~\ref{sec:results}). Selected bits concentrate in TCP options, IPv4 TTL, and TCP window size, consistent with TTL defaults (64 on Linux, 128 on Windows). This 39-fold reduction is a circuit constraint, not a classifier choice (Section~\ref{sec:budget}). The classical baseline uses the same 20 features. Caveat: the ranking was fitted on a split that does not coincide with evaluation, and 17{,}224 of 21{,}529 scored packets (80.0\%) fall inside its training data. Repeating the ranking on the training fold alone bounds the optimism at 0.0009 macro F1 (Section~\ref{sec:budget}).

\paragraph{Train/test split, label encoding, and batching.}
The label is the sending host's operating system: one of the twelve victim-network machines of Table~\ref{tab:classes} (the Kali and Windows attacker machines are not classes). Labels are encoded to 12 integer classes and the data split 80/20 with stratification on the label, giving 86{,}113 training and 21{,}529 held-out packets. Stratification changes scikit-learn's partitioning algorithm, so an identical seed with and without it yields unrelated splits (20.0\% test-set overlap, exactly chance); every comparison here is re-run on one split.

The distribution is imbalanced (Table~\ref{tab:classes}): the largest class holds 15.5 times the packets of the rarest. We address this with inverse-frequency class weights in the loss rather than resampling, preserving the natural distribution; Section~\ref{sec:results} reports that resampling performed worse. Batches of 512 give 169 batches per epoch. No normalisation is applied: nPrint values are already ternary and the encoding of Section~\ref{sec:circuit} consumes them directly.

\paragraph{One host per class.}
Each class in our data comes from a single host (one source IP), so packets from the same machine, and the same sessions, fall on both sides of a random split. A held-out-host evaluation is impossible on this capture: holding out a host deletes its class. As a stricter check we split each host's packets in capture order (first 80\% train, last 20\% test). XGBoost falls from 0.348 to 0.309 macro F1 on the 20 features and from 0.655 to 0.382 on all 783. Other results use the random split and measure same-host, same-day performance; cross-host generalisation needs a multi-host capture.

\section{Quantum Circuit Architecture}
\label{sec:circuit}

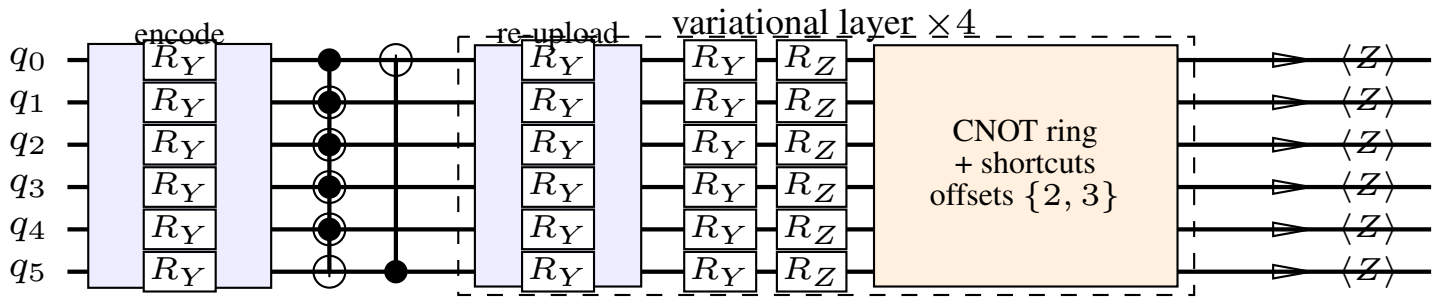
\begin{figure}[t]
\centering
\begin{tikzpicture}[x=0.55cm, y=0.28cm, font=\scriptsize]
  \foreach \y in {0,1,2,3,4,5} {
    \draw[thick] (0,-\y) -- (16.4,-\y);
    \node[left] at (0,-\y) {$q_{\y}$};
  }
  \fill[blue!7] (0.25,0.38) rectangle (2.45,-5.38);
  \draw (0.25,0.38) rectangle (2.45,-5.38);
  \foreach \y in {0,1,2,3,4,5} {
    \node[fill=white,draw,inner sep=1.0pt,font=\tiny] at (1.35,-\y) {$R_Y$};
  }
  \node[font=\tiny] at (1.35,0.62) {encode};
  \foreach \y in {0,1,2,3,4} {
    \filldraw (3.15,-\y) circle (2.0pt);
    \draw[thick] (3.15,-\y) -- (3.15,-\y-1);
    \draw (3.15,-\y-1) circle (3.0pt);
    \draw (3.02,-\y-1) -- (3.28,-\y-1);
    \draw (3.15,-\y-1-0.13) -- (3.15,-\y-1+0.13);
  }
  \filldraw (3.95,-5) circle (2.0pt);
  \draw[thick] (3.95,-5) -- (3.95,0);
  \draw (3.95,0) circle (3.0pt);
  \draw (3.82,0) -- (4.08,0);
  \draw (3.95,-0.13) -- (3.95,0.13);
  \draw[dashed] (4.7,0.55) rectangle (13.55,-5.55);
  \node[font=\scriptsize] at (9.1,0.82) {variational layer $\times 4$};
  \fill[blue!7] (4.9,0.35) rectangle (6.9,-5.35);
  \draw (4.9,0.35) rectangle (6.9,-5.35);
  \foreach \y in {0,1,2,3,4,5} {
    \node[fill=white,draw,inner sep=1.0pt,font=\tiny] at (5.9,-\y) {$R_Y$};
  }
  \node[font=\tiny] at (5.9,0.58) {re-upload};
  \foreach \y in {0,1,2,3,4,5} {
    \node[fill=white,draw,inner sep=1.0pt,font=\tiny] at (7.85,-\y) {$R_Y$};
    \node[fill=white,draw,inner sep=1.0pt,font=\tiny] at (8.95,-\y) {$R_Z$};
  }
  \fill[orange!12] (9.7,0.35) rectangle (13.35,-5.35);
  \draw (9.7,0.35) rectangle (13.35,-5.35);
  \node[align=center,font=\tiny] at (11.52,-2.5) {CNOT ring\\[-1pt]+ shortcuts\\[-1pt]offsets $\{2,3\}$};
  \foreach \y in {0,1,2,3,4,5} {
    \draw (14.5,-\y+0.16) -- (14.5,-\y-0.16) -- (14.95,-\y) -- cycle;
    \node[font=\tiny,right] at (15.05,-\y) {$\langle Z\rangle$};
  }
\end{tikzpicture}
\caption{6-qubit drawing of the 20-qubit 4-layer circuit. Offsets $\{2,3\}$ are the analogue of $\{5,10\}$ at full width (quarter-way and antipodal; 60 two-qubit gates per layer).}
\label{fig:circuit}
\end{figure}

The circuit is the model's learned feature extractor: it embeds a 20-element ternary input vector into a quantum state, applies trainable rotations and fixed entangling operations, and produces 20 real-valued measurements for the classical head. Figure~\ref{fig:circuit} shows its structure.

Each of the 20 selected features is assigned to one qubit, so the register spans $2^{20}=1{,}048{,}576$ complex amplitudes. Twenty qubits is a practical bound rather than a principled one: a state-vector simulator stores every amplitude explicitly, and both memory and per-gate cost double with each qubit added (Section~\ref{sec:limitations}).

\paragraph{Angle encoding.}
nPrint features are ternary, $x_i\in\{-1,0,+1\}$ ($-1$ = absent field). We encode each as a $Y$-rotation
\begin{equation}
R_Y\!\left(\tfrac{(x_i+1)\pi}{2}\right):\quad
-1\mapsto\lvert 0\rangle,\quad
0\mapsto \tfrac{1}{\sqrt{2}}(\lvert 0\rangle+\lvert 1\rangle),\quad
+1\mapsto\lvert 1\rangle,
\label{eq:ternary}
\end{equation}
placing the three values at three distinct Bloch latitudes.

The conventional binary encoding $R_Y(x_i\pi)$ maps $-1$ and $+1$ to the same physical state (Section~\ref{sec:encoding}). Equation~\eqref{eq:ternary} costs no extra gates, and zero-valued features sit in superposition on the equator, so the first entangling layer genuinely entangles rather than permuting basis states.

\paragraph{Entanglement.}
After encoding we apply a ring of CNOTs, $\mathrm{CNOT}(q_i\to q_{(i+1)\bmod 20})$ for all $i$, and repeat that ring at the end of every variational layer. A nearest-neighbour ring propagates correlations slowly: at four layers, distant qubits (TTL bits vs.\ TCP options) do not interact in time. We therefore add fixed long-range shortcuts $\mathrm{CNOT}(q_i\to q_{(i+k)\bmod 20})$ for $k\in\{5,10\}$ after each ring, giving 60 two-qubit gates per layer. Every qubit pair is then reachable within a single layer. The shortcuts carry no trainable parameters.

\paragraph{Variational ansatz.}
The trainable portion comprises four layers. Each layer re-encodes the input features under Equation~\eqref{eq:ternary}---data re-uploading~\citep{perez2020reuploading}---then applies a trainable $R_Y(\theta_{\ell,i,0})$ and $R_Z(\theta_{\ell,i,1})$ on every qubit, followed by the entangling pattern above. With 4 layers, 20 qubits, and 2 rotations each, the circuit holds $4\times 20\times 2=160$ trainable angles.

Re-uploading lifts the circuit beyond a first-order function of its input~\citep{perez2020reuploading}; $R_Y$+$R_Z$ lets each layer reach any single-qubit pure state, at twice the parameters of $R_Y$-only templates.

\paragraph{Measurement.}
After the variational layers we measure the Pauli-$Z$ expectation of every qubit, $m_i=\langle\psi\rvert Z_i\lvert\psi\rangle\in[-1,+1]$, giving 20 values. Measuring all three Pauli axes (60 outputs) roughly doubled epoch time without a commensurate gain, so we measure $Z$ only.

\paragraph{Gate count.}
Per sample the circuit applies 20 $R_Y$ gates for the initial encoding and 20 CNOTs for the first ring; each of the four layers then adds 20 $R_Y$ for re-uploading, 20 $R_Y$ and 20 $R_Z$ trainable rotations, and 60 CNOTs (ring plus two shortcut sets). The total is 520 gates: 260 single-qubit and 260 two-qubit. The two-qubit count governs feasibility on hardware and is analysed in Section~\ref{sec:limitations}.

\section{Hybrid Model Architecture}
\label{sec:hybrid}

The hybrid model combines the circuit of Section~\ref{sec:circuit} with a small classical network in a single PyTorch \texttt{nn.Module}, trained end-to-end by backpropagation.

\texttt{qml.qnn.TorchLayer} wraps the QNode as a standard \texttt{nn.Module}, exposing the 160 variational angles as a $(4,20,2)$ parameter tensor. The surrounding model sees an ordinary layer $(\mathrm{batch},20)\to(\mathrm{batch},20)$.

\paragraph{Classical head design.}
The head maps quantum measurements to class logits. Its input concatenates the 20 Pauli-$Z$ expectations with the 20 raw input features via a residual skip connection, giving 40 dimensions, and passes them through batch normalisation, a 128-unit hidden layer with ReLU, dropout at $p=0.1$, and a linear projection to 12 classes:
\begin{equation}
\hat{y}=W_2\,\mathrm{Drop}\bigl(\mathrm{ReLU}(W_1\,\mathrm{BN}([m\Vert x])+b_1)\bigr)+b_2.
\label{eq:head}
\end{equation}

The skip connection is deliberate and consequential. It guarantees the hybrid model cannot underperform a classical network on the same features, since the head can ignore the circuit entirely. It also means a good final F1 does not demonstrate that the circuit contributes anything---a limitation we return to in Section~\ref{sec:limitations}. The head is kept small so that representational capacity concentrates in the circuit.

\paragraph{Parameter budget.}
The circuit holds 160 trainable rotation angles. The head holds 80 in batch normalisation, $40\times 128+128=5{,}248$ in the first linear layer, and $12\times 128+12=1{,}548$ in the output layer, for 6{,}876. The hybrid model therefore trains 7{,}036 parameters, of which 2.3\% are quantum.

\section{Training Procedure}

Training updates the 160 quantum rotation angles and the 6{,}876 classical head parameters together, under a single Adam optimizer.

\paragraph{Loss function.}
We train with a class-weighted focal loss ($\gamma=2.0$). Focal modulation down-weights examples the model already classifies confidently, concentrating gradient on the confusable Windows variants; inverse-frequency class weights address the $15.5\times$ imbalance of Section~\ref{sec:data}. Weights are normalised to sum to the class count, so average loss magnitude stays comparable to the unweighted case while rare-class samples contribute proportionally more. The weight ratio between the rarest and most common class is therefore also approximately 15.5---an amplification whose interaction with quantum gradient noise we examine in Section~\ref{sec:collapses}.

\paragraph{Gradients, optimizer, and schedule.}
A single autograd graph runs from the input batch through the circuit, head, and loss; the backward pass uses adjoint differentiation~\citep{jones2020adjoint} through the circuit. Both halves are exact. One Adam step updates both parameter groups at a base learning rate of 0.005. For the first three epochs the rate ramps linearly from $\eta/10$. Beyond warmup, \texttt{ReduceLROnPlateau} halves the rate after five epochs without validation improvement.

The scheduler begins tracking only after warmup, so it never observes pre-warmup epochs. In the reported run the best epoch fell inside that blind spot; no reduction ever fired, and the run continued at full rate through epochs that never improved on the peak.

Gradients are clipped to a global norm of 0.75. We log quantum and classical norms separately every 50 batches; a vanishing quantum norm beside a healthy classical one would indicate a barren plateau~\citep{mcclean2018barren,cerezo2021barren}.

We checkpoint whenever validation weighted F1 improves and stop after ten epochs without improvement. Each checkpoint pairs a PyTorch \texttt{state\_dict} with a JSON configuration (circuit geometry, entangler, measured axes, selected feature indices, label mapping).

\section{Results}
\label{sec:results}

\paragraph{Epoch-by-epoch training progression.}
The reported model completed ten epochs at roughly 17.7 hours each before being stopped manually during epoch 11. Training loss fell sharply through warmup, from 0.756 to 0.456 by epoch 3, then flattened: the remaining seven epochs moved it only from 0.456 to 0.443.

Validation weighted F1 peaked early, at 0.4122 in epoch 3 (48.80\% accuracy), and no later epoch matched it. Epochs 4 through 10 oscillated between 0.340 and 0.394 with no upward trend, while loss continued to decrease monotonically---loss and validation F1 decoupled after epoch 3. We report the epoch-3 checkpoint.

\paragraph{Per-class F1 variance.}
The aggregate figure conceals wide per-class variation. macOS saturates at 0.97 F1 from epoch 2, its TCP/IP signature being sharply distinct from the Linux and Windows families. At the other extreme several classes never learn: Ubuntu 14.04 64-bit peaks at 0.30, Windows 7 Pro at 0.30, and Windows 10 Pro at 0.53, all oscillating without trend.

The dominant pattern is mutual exclusion between confusable pairs. Across epochs, \texttt{windows-10} and \texttt{windows-10-pro} score either $0.68/0.02$ or $0.07/0.53$ and never both well: the model locates the cluster but attributes it to one member per epoch. \texttt{ubuntu-14.4-64b} and \texttt{ubuntu-16.4-32b} alternate the same way. Neither pair is one operating system under two names (Table~\ref{tab:classes}): the Windows~10 hosts differ in edition and architecture, the Ubuntu hosts in architecture and release, hence kernel. Both collide in the 20 selected bits: XGBoost on the same features fails on the same classes (F1 $0.68/0.04$ and $0.02/0.08$) but reaches $0.66/0.51$ and $0.69/0.57$ on all 783.

\paragraph{Development trajectory and negative results.}
The reported configuration was reached over eight runs and roughly 1{,}400 GPU-hours (Table~\ref{tab:dev}). All runs are single-seed.

\begin{table}[t]\renewcommand{\arraystretch}{0.92}
\caption{Development sequence. ``Change'' is relative to the preceding run. Validation F1 is weighted F1, the metric the trainer selects on. Runs 4 and 5 were halted early once the trajectory was clear.}
\label{tab:dev}
\centering
\footnotesize
\setlength{\tabcolsep}{3.5pt}
\begin{tabularx}{\linewidth}{@{}c >{\raggedright\arraybackslash}X ccc@{}}
\toprule
Run & Change & F1 & Acc. & Ep. \\
\midrule
1 & baseline: linear CNOT chain, $R_Y(x\pi)$, head $20\to 32$, weighted CE, LR $0.01$ & 0.3483 & 42.9\% & 13 \\
2 & class-balanced dataset; clip $1.0\to 0.5$; LR $0.01\to 0.003$ & 0.2946 & 34.4\% & 11 \\
3 & star topology; data re-uploading; head $32\to 64$ & 0.3510 & 42.9\% & 26 \\
4 & ring topology; $Z{+}X{+}Y$ (60 obs.); wider head; focal loss; \texttt{f\_classif} & 0.1080 & 15.2\% & 4 \\
5 & revert features and loss to MI + CE; retain Run 4 architecture & 0.3231 & 39.3\% & 4 \\
6 & ternary encoding (Eq.~\eqref{eq:ternary}); CNOT ring; focal loss reinstated & 0.3006 & 37.6\% & 5 \\
7 & \texttt{ring\_long} entangler; $Z$-only (20 obs.) & 0.3323 & 41.3\% & 4 \\
8 & XGBoost gain-ranked features (circuit unchanged from Run 7) & 0.4122 & 48.8\% & 10 \\
\bottomrule
\end{tabularx}
\end{table}

Two observations constrain interpretation. Run 4 changed entangler, measurement basis, head width, loss, and feature criterion at once, yielding the worst result (quantum gradient norms an order of magnitude below every other run). A controlled revert localised the cause to feature selection---\texttt{f\_classif} chose 14 of 20 features with near-identical scores---not to the loss, reinstated in Run 6. The largest single improvement was classical: Runs 7 and 8 are identical except mutual information versus XGBoost gain, which raised weighted F1 from 0.3323 to 0.4122 (24\% relative) and accuracy from 41.3\% to 48.8\%. Correcting the encoding defect in Run 6 did not by itself raise the score (0.3006 against 0.3231), though that run also changed the entangler and loss. Run 7 to Run 8 is the one cleanly isolated variable.

\paragraph{Comparison against classical baseline.}
We compare against XGBoost under conditions held identical wherever they can be: byte-identical data, the same 783-column removal basis, the same 20 gain-ranked features, the same stratified split (seed 42, 21{,}529 held-out packets), and \texttt{max\_depth=10} without tuning or class weighting. We additionally report XGBoost on all 783 features as an unconstrained-classical reference. All three models are scored on the same predictions at three label granularities (Table~\ref{tab:headtohead}).

\begin{table}[t]\renewcommand{\arraystretch}{0.92}
\begin{minipage}[t]{0.55\linewidth}
\caption{All models on the identical held-out split (21{,}529 packets). 11-class merges windows-10 with windows-10-pro; 3-family is mac/Ubuntu/Windows.}
\label{tab:headtohead}
\centering
\small
\setlength{\tabcolsep}{4pt}
\begin{tabular}{@{}llccc@{}}
\toprule
Model & View & Acc. & Macro F1 & Wgt.\ F1 \\
\midrule
\multirow{3}{*}{\shortstack[l]{Hybrid QML\\(20 qubits)}}
  & 12-class & 0.4880 & 0.3654 & 0.4122 \\
  & 11-class & 0.6547 & 0.4135 & 0.6601 \\
  & 3-family & 0.9941 & 0.9861 & 0.9941 \\
\addlinespace
\multirow{3}{*}{\shortstack[l]{XGBoost\\same 20 features}}
  & 12-class & 0.4983 & 0.3480 & 0.4074 \\
  & 11-class & 0.6662 & 0.3938 & 0.6547 \\
  & 3-family & 0.9945 & 0.9872 & 0.9945 \\
\addlinespace
\multirow{3}{*}{\shortstack[l]{XGBoost\\all 783 features}}
  & 12-class & 0.6383 & 0.6547 & 0.6339 \\
  & 11-class & 0.7946 & 0.6905 & 0.7938 \\
  & 3-family & 0.9959 & 0.9903 & 0.9959 \\
\bottomrule
\end{tabular}
\end{minipage}\hfill
\begin{minipage}[t]{0.43\linewidth}
\caption{The 12 class labels, one host each. ``Host'' is quoted from the dataset documentation~\citep{sharafaldin2018cicids}.}
\label{tab:classes}
\centering
\footnotesize
\setlength{\tabcolsep}{4pt}
\begin{tabular}{@{}llr@{}}
\toprule
Class label & Host & Share \\
\midrule
\texttt{mac-os-x} & MAC & 10.38\% \\
\texttt{ubuntu-14.4-32b} & Ubuntu 14.4, 32B & 3.32\% \\
\texttt{ubuntu-14.4-64b} & Ubuntu 14.4, 64B & 3.85\% \\
\texttt{ubuntu-16.4-32b} & Ubuntu 16.4, 32B & 4.38\% \\
\texttt{ubuntu-16.4-64b} & Ubuntu 16.4, 64B & 4.99\% \\
\texttt{ubuntu-server} & Ubuntu server 12 & 4.03\% \\
\texttt{ubuntu-web-server} & Web server 16 & 1.75\% \\
\texttt{windows-vista} & Win Vista, 64B & 3.63\% \\
\texttt{windows-7-pro} & Win 7 Pro, 64B & 5.01\% \\
\texttt{windows-8.1} & Win 8.1, 64B & 8.45\% \\
\texttt{windows-10} & Win 10, 64B & 27.05\% \\
\texttt{windows-10-pro} & Win 10, pro 32B & 23.16\% \\
\bottomrule
\end{tabular}
\end{minipage}
\end{table}

Feature-matched, the two are indistinguishable: the hybrid model leads by 0.017 macro F1 and trails by 1.0 accuracy point. We characterise this as \emph{parity, not a win}. \emph{Uncertainty:} a paired bootstrap over held-out packets puts the 0.017 margin at 95\% CI $[0.011, 0.023]$, but this captures test-set sampling only; the hybrid is single-seed, and seed-to-seed variation in training is not reflected in that interval. \emph{Baseline strength:} class-weighting XGBoost lowers its macro F1 to 0.336, and 3-fold cross-validation on the training fold over depth, learning rate, and weighting selects the defaults reported here. One asymmetry remains: the neural models are best-epoch checkpoints selected on the scored split, which can only favour them. The same pattern holds when the two Windows~10 variants are merged ($+0.020$ macro F1, $-1.2$ accuracy points on the same predictions re-scored), so parity reflects robustness to label granularity rather than an artefact of the one pair this basis cannot separate.

Two results are firmer. Family-level classification is not a quantum differentiator---all three models sit between 99.4\% and 99.6\%, with the feature-matched baseline marginally ahead of the hybrid model---so that boundary is a property of the feature basis. And unconstrained XGBoost nearly doubles macro F1, from 0.3480 to 0.6547, on data the hybrid model cannot reach. Section~\ref{sec:budget} examines what that gap implies.

\section{Analysis and Discussion}

\subsection{Why the Collapses Happened}
\label{sec:collapses}

Early runs using class-weighted cross-entropy at a learning rate of 0.01 failed abruptly mid-training: validation accuracy fell from 38.6\% to 24.2\% in one epoch, recovered, then fell to 19.7\% two epochs later, all while training loss decreased monotonically. We attribute this to inverse-frequency weighting interacting with the structure of variational gradients. A misclassified rare sample produces a gradient roughly 15.5 times larger than an equivalent majority-class error, while each variational angle modulates a unitary acting on the full $2^{20}$-amplitude state---so a weighted step along an interference-sensitive direction alters measurement patterns for many samples at once, not only those that provoked it. Halving the learning rate ended the collapses, and no run at 0.005 reproduced them.

This is a candidate explanation rather than a proven mechanism; an ablation with uniform class weights would test it.

\subsection{A Silent Encoding Collapse: Sentinel Aliasing}
\label{sec:encoding}

\paragraph{The defect.}
nPrint encodes an absent header field as $-1$, precisely so that ``not present'' stays distinguishable from ``present and zero'' (Section~2). Our original encoding, $R_Y(x_i\pi)$, is the natural choice for binary inputs but not for ternary ones, because $R_Y(-\pi)=-R_Y(\pi)$: the operators differ only by a scalar, a global phase. Hence
\begin{equation}
R_Y(-\pi)\lvert 0\rangle = -\lvert 1\rangle \equiv \lvert 1\rangle = R_Y(\pi)\lvert 0\rangle,
\label{eq:alias}
\end{equation}
so ``field absent'' and ``bit set'' enter the circuit as the same physical state. Global phase is unobservable, and no later gate or measurement recovers the difference. Data re-uploading does not help: the scalar factors out of the whole state, layer after layer, and cancels in every expectation value.

\paragraph{Confirmation.}
On the production geometry, flipping all 13 $-1$ entries of a representative input to $+1$---changing 65\% of the vector---moved every Pauli-$Z$ expectation by at most $3.3\times 10^{-16}$, floating-point noise. Under Equation~\eqref{eq:ternary} the same flip produces $4.0\times 10^{-3}$. A check across 60 observables bounded the deviation at $6\times 10^{-8}$, confirming the loss is not an artifact of measuring one axis.

\paragraph{Consequence.}
Since $R_Y(0)\lvert 0\rangle=\lvert 0\rangle$ while $R_Y(\pm\pi)\lvert 0\rangle\equiv\lvert 1\rangle$, the circuit received $\lvert x_i\rvert$: the ternary input collapsed to a binary indicator separating ``this bit is zero'' from ``this bit is set or the field is absent.'' For OS fingerprinting that conflates two situations of opposite diagnostic meaning---a host that negotiated a TCP option and set the bit, and one that sent no options at all.

Severity depends on sentinel frequency, and here it dominates. Across the 20 features used by our early runs, 54.75\% of all input values are $-1$; on the final gain-ranked basis the share is 37.32\%, with two features absent in 96.95\% of packets. More than half the early input signal was therefore aliased away before the variational layers saw it. Those runs had no residual path, so the loss was unrecoverable end-to-end. Later configurations added the skip connection of Section~\ref{sec:hybrid}, which is a subtler hazard: the $-1$ values then bypass the circuit and reach the head intact, so absent-versus-set was still learned, but entirely classically.

Every routine diagnostic passes in its presence: shapes are correct, gradients flow, loss decreases, per-class F1 varies plausibly. Only an explicit check that two semantically distinct inputs yield distinguishable measurements catches it. Any $R_Y(x\pi)$ encoding over a negative sentinel will alias it onto a legitimate value; sentinel encoding is standard in network-traffic representations. This defect was present through our first five runs; all results in Section~\ref{sec:results} use Equation~\eqref{eq:ternary}.

\subsection{Locating the Bottleneck: Quality Versus Feature Budget}
\label{sec:budget}

Section~\ref{sec:results} shows both models far below what XGBoost achieves on the full 783-column representation. Quantifying that gap against feature budget converts a limitation of our experiment into a measurement that constrains future work, because our circuit encodes one feature per qubit: the feature budget \emph{is} the qubit count.

We rank all 783 leak-free features by XGBoost gain, fitting the ranking only on the training fold, and train on the top $k$ for a range of budgets, holding the split and hyperparameters fixed. The curve is therefore internally consistent and free of selection leakage. Of the 783 columns, 291 receive nonzero gain.

Table~\ref{tab:budget} reports the result. Quality rises steeply and monotonically to roughly 120--160 features and is flat thereafter: rows beyond $k=160$ sit about 0.02 below the peak (0.6729), a difference we do not interpret, by the same standard we apply to Table~\ref{tab:headtohead}. The 20-feature budget our register permits sits far down the steep portion: XGBoost reaches 0.3471 macro F1 there, 52\% of what it attains at saturation.

\begin{table}[t]\renewcommand{\arraystretch}{0.92}
\caption{XGBoost quality versus feature budget on the identical stratified held-out split (21{,}529 packets). Under one-feature-per-qubit encoding, $k$ is the qubit count a VQC would require. Ranking is fit on the training fold alone, so $k{=}20$ is 0.3471 vs.\ Table~\ref{tab:headtohead}'s 0.3480 (0.0009 selection optimism, Section~\ref{sec:data}). The $k{=}783$ row likewise differs slightly: XGBoost breaks ties by column index.}
\label{tab:budget}
\centering
\footnotesize
\setlength{\tabcolsep}{6pt}
\begin{tabular}{rccc}
\toprule
$k$ features & Accuracy & Macro F1 & Weighted F1 \\
\midrule
  5 & 0.4108 & 0.1650 & 0.2780 \\
 10 & 0.4411 & 0.2684 & 0.3474 \\
 20 & 0.4981 & 0.3471 & 0.4074 \\
 30 & 0.5213 & 0.3971 & 0.4543 \\
 40 & 0.5629 & 0.4745 & 0.5562 \\
 60 & 0.6108 & 0.5863 & 0.6049 \\
 80 & 0.6358 & 0.6337 & 0.6241 \\
120 & 0.6528 & 0.6715 & 0.6474 \\
160 & 0.6538 & 0.6729 & 0.6491 \\
240 & 0.6372 & 0.6511 & 0.6329 \\
320 & 0.6362 & 0.6489 & 0.6318 \\
480 & 0.6362 & 0.6489 & 0.6318 \\
783 & 0.6348 & 0.6520 & 0.6305 \\
\bottomrule
\end{tabular}
\end{table}

Two consequences follow. Roughly half the achievable version-level discrimination is unavailable to any classifier restricted to 20 inputs, quantum or classical, and the hybrid model's 0.3654 sits inside that band rather than below it. And the curve converts the bottleneck into a target: under one-feature-per-qubit encoding, saturation would need 120--160 qubits (Section~\ref{sec:limitations}).

Three qualifications: the curve is measured with XGBoost, so it shows that the information is present at a given budget, not that a VQC would extract it; one feature per qubit is a property of this angle encoding, not a fundamental limit---amplitude encoding packs $2^n$ values into $n$ qubits, so 120--160 features need not mean 120--160 qubits; and under the capture-order split of Section~\ref{sec:data}, 20 features retain 81\% of all-feature macro F1 (0.309 vs.\ 0.382), so part of the gap is same-session memorisation that wider inputs exploit.

\section{Limitations and Future Work}
\label{sec:limitations}

\paragraph{Register width bounds evaluation, not the task.}
Under one-feature-per-qubit encoding, a full 783-feature model requires 783 qubits. A state-vector simulator stores $2^n$ amplitudes (16~MB at 20 qubits, 16~GB at 30); exact simulation becomes infeasible beyond roughly 35--40 qubits on any machine. Saturation needs 120--160 features (Section~\ref{sec:budget}), so this architecture can only be evaluated at full feature width on quantum hardware. The task itself remains classically tractable: gradient boosting on all 783 features trains in 14 seconds on a CPU. This is a limit on how the quantum approach can be \emph{evaluated}, not evidence of an advantage.

\paragraph{The circuit's contribution.}
Because the head receives raw features through the skip connection (Section~\ref{sec:hybrid}), the model contains a classical network over the same 20 features. Our results establish that the hybrid is not better than a classical model on these features; they do not isolate what the circuit alone contributes. Hybrid results also remain single-seed.

\paragraph{Simulation versus hardware.}
On hardware, parameter-shift gradients~\citep{mitarai2018qcl,schuld2019gradients} add circuit evaluations and sampling variance, and 260 two-qubit gates at a $10^{-3}$ error rate accumulate about 23\% error before SWAP routing. Scaling to 120--160 qubits would also need barren-plateau diagnostics~\citep{mcclean2018barren,cerezo2021barren} and structured initialisation~\citep{grant2019init}.

\paragraph{An evaluation protocol for quantum layers.}
We regard the protocol, more than the score, as this work's reusable contribution. A claim that a quantum layer helps should be tested against (i)~a feature-matched classical baseline on byte-identical data and one stratified split; (ii)~a loss-matched control that removes the circuit and holds head, features, loss, and split fixed; and (iii)~held-out macro F1, since weighted F1 hides minority classes. Under one-feature-per-qubit encoding, gains from added qubits must also be compared with a classical model given the same added features (Table~\ref{tab:budget}), because qubit count and feature budget move together. Verifying encoding injectivity (Section~\ref{sec:encoding}) belongs before all of these.

\paragraph{Loading network data onto qubits.}
The pipeline is reusable beyond OS fingerprinting: any nPrint-encoded traffic (intrusion, application, or device classification) can enter a circuit the same way, provided the sentinel is encoded injectively. On hardware, task accuracy alone is a weak benchmark, since with a classical bypass it need not track circuit fidelity. Next steps: a circuit-only variant, hybrid seeds, a multi-host capture, and encodings that decouple feature count from qubit count.

\section{Conclusion}

On identical data, features, and split, the hybrid model reaches parity with XGBoost (Table~\ref{tab:headtohead}); the margin is single-seed, so we claim no quantum advantage. Firmer than that comparison: $R_Y(x\pi)$ aliases nPrint's absent-field sentinel onto bit-set, destroying 37--55\% of the input, and under a random split 20 features recover only 52\% of saturating macro F1 (0.6729 at $\sim$160 features). Register width limits how far the quantum approach can be evaluated, not what the task requires. The paper offers a worked path from packet captures to qubits, a non-cryptographic use of quantum computing in security, and a protocol (Section~\ref{sec:limitations}) for testing whether such a layer earns its cost.

{\small
\bibliographystyle{plainnat}
\bibliography{refs-camera-ready}
}

\end{document}